\documentclass[11pt]{article}
\usepackage[T1]{fontenc}
\usepackage{amsmath,amssymb,amsthm,mathtools}
\usepackage[margin=1.1in]{geometry}
\usepackage{natbib}
\usepackage{booktabs,longtable,array,tabularx}
\usepackage{tikz}
\usetikzlibrary{positioning,arrows.meta,calc}
\usepackage{placeins}
\tikzset{
  audit/node/.style={rectangle,draw=black,rounded corners=1.5pt,
    text width=3.65cm,minimum height=0.95cm,inner sep=4pt,
    align=center,font=\footnotesize,fill=white},
  audit/refuted/.style={audit/node,line width=0.8pt,fill=black!7},
  audit/qualified/.style={audit/node,dashed,fill=black!3},
  audit/edge/.style={-{Stealth[length=1.8mm,width=1.3mm]},
    draw=black,line width=0.45pt,rounded corners=2pt},
  audit/note/.style={font=\scriptsize,fill=white,inner sep=1.2pt,align=center}
}
\usepackage{hyperref}
\hypersetup{colorlinks=true,linkcolor=blue,citecolor=blue,urlcolor=blue}
\newtheorem{theorem}{Theorem}
\newtheorem{proposition}[theorem]{Proposition}

\newtheorem{corollary}[theorem]{Corollary}
\theoremstyle{remark}
\newcommand{\R}{\mathbb R}
\newcommand{\ind}{\mathbf 1}
\newcommand{\G}{\mathcal G}
\newcommand{\X}{\mathcal X}
\newcommand{\norm}[1]{\lVert#1\rVert}
\title{A Comment on ``The Converse Envelope Theorem''}
\author{Shuo Li Liu}
\date{25 October 2026}
\begin{document}
\maketitle
\begin{abstract}
Sinander's Lemma~2(ii)$\Rightarrow$(i) is false: a decision rule satisfies the outer first-order condition while the two sides of the envelope formula are $1$ and $0$. A second counterexample combines compact actions, jointly continuous payoffs, and an optimal decision rule whose deviation integrals are undefined. The stated payoff assumptions induce a supremum metric and a topology on payoff-equivalence classes. We expose errors in the implementability proof and the definition of the strict outer Spence--Mirrlees condition, and refute the convergence result used in selling information. We prove a repaired envelope theorem for measurable profile paths and continuity of preferences in binary information sales with prior $1/2$.
\end{abstract}

\section{Optimality without a well-defined outer first-order condition}
The converse envelope theorem of \citet{Sinander2022} characterizes the envelope formula through an outer first-order condition. Our counterexample disproves the claimed well-definedness of that condition under the stated fixed-action type assumptions \citep[Section 1]{Sinander2022}. Compact actions and continuous payoffs coexist with an optimal decision rule whose shifted payoffs are nonmeasurable. Section~\ref{sec:repair} proves the repaired identity for measurable profile paths. Section~\ref{sec:scope} establishes four further failures in the published argument. The appendices give the proofs and trace their dependencies.

\subsection{Formulation}
Let $T=[0,1]$, let $\X$ be a set, and let $f:\X\times T\to\R$. A decision rule $X:T\to\X$ induces
\[
 V(s)=f(X(s),s),\qquad D(s)=f_2(X(s),s),
\]
where $f_2$ is the interior type derivative. For $0<r<t<1$ and shifts that keep $[r+h,t+h]\subset T$, set
\begin{equation}\label{eq:J}
 J_{r,t}(h)=\int_r^t f(X(s+h),s)\,ds.
\end{equation}
The outer first-order condition requires $J_{r,t}'(0)=0$ on every interior interval, with $J_{r,t}$ defined in a neighborhood of zero. All integrals are ordinary Lebesgue integrals on their integrable domains.

The envelope formula is
\begin{equation}\label{eq:env}
 V(t)-V(r)=\int_r^t D(s)\,ds.
\end{equation}
The basic assumptions in \citet[Sections 2--3]{Sinander2022} require fixed-action type derivatives and absolute equicontinuity. ``Outer'' means differentiating after integration.

\subsection{The counterexample}
Choose a non-Lebesgue-measurable rational-equivalence transversal $A\subset[1/3,2/3]$. Fix $r=1/4$ and $t=3/4$.

\begin{theorem}[A smooth envelope with undefined shifted integrals]\label{thm:counter}
There are payoffs on the nominal action set $[0,1]^2$ and an everywhere optimal decision rule such that every fixed-action profile is differentiable and $2$-Lipschitz, $V=D=0$, and the integrand in \eqref{eq:J} is not Lebesgue measurable for every $0<|h|<1/12$.
\end{theorem}
\begin{proof}
For $x=(u,y)$ define
\[
 f((u,y),s)=-\ind_A(y)(s-u)^2,\qquad X(s)=(s,s).
\]
Each profile is polynomial, with derivative $-2\ind_A(y)(s-u)$ bounded in absolute value by $2$ on $T$. For $h\ne0$, the divided-difference supremum is
\[
 \sup_{(u,y)\in[0,1]^2}\left|\frac{f((u,y),s+h)-f((u,y),s)}h\right|
 =\max\{|2s+h|,|2s+h-2|\}.
\]
Since $A\ne\varnothing$, the coefficient can equal $1$. The absolute affine expression attains its maximum at an endpoint in $u$. The displayed function is continuous and bounded by $2$ when $s,s+h\in T$. Extending it by zero outside this domain gives a measurable, uniformly integrable family. This verifies absolute equicontinuity.

Nonpositive payoffs and $V=D=0$ give optimality and \eqref{eq:env}.

For a nonzero shift,
\[
 f(X(s+h),s)=-h^2\ind_A(s+h).
\]
For $0<|h|<1/12$, the set $A-h$ lies in $[r,t]$. Measurability there, division by $-h^2$, and extension by zero would make $\ind_{A-h}$ measurable on $\R$. Translation would make $A$ measurable, a contradiction.
\end{proof}

\begin{proposition}[Compact actions do not regularize every selector]\label{prop:compactexample}
The same failure is possible with a compact metric action space and a jointly continuous payoff, although a measurable optimal decision rule also exists.
\end{proposition}
\begin{proof}
Take $\X=[0,1]\times\{0,1\}$ and
\[
 F((u,c),s)=-c(s-u)^2,\qquad \widehat X(s)=(s,\ind_A(s)).
\]
The payoff is jointly continuous and the preceding calculations apply. The constant rule $s\mapsto(0,0)$ is also optimal and has zero deviation payoffs.
\end{proof}

\paragraph{Where domination stops.}
Let
\[
 \begin{aligned}
 \phi_h(s)&=\frac{V(s+h)-V(s)}h,\\
 \psi_h(s)&=\frac{f(X(s+h),s+h)-f(X(s+h),s)}h,\\
 \chi_h(s)&=\frac{f(X(s+h),s)-f(X(s),s)}h.
 \end{aligned}
\]
Here $\phi_h=\psi_h+\chi_h$, and the example gives $0=h\ind_A(s+h)-h\ind_A(s+h)$. The nonmeasurable components cancel. A measurable bound on their absolute values does not establish $L^1$ membership. The Identity Lemma (unnumbered, Appendix~A.3) and Lemma~2 (Appendix~A.4) of \citet{Sinander2022} require measurability as well as domination.

\section{A sufficient repair}\label{sec:repair}
Put $C=C([0,1],\R)$ with the supremum norm and let
\[
 \Phi(x)=f(x,\cdot),\qquad g(s)=\Phi(X(s)).
\]
Assume Borel measurability of $g$. Appendix~\ref{app:representation} supplies verification criteria and proves compactness of the selected profile family.

\begin{theorem}[The repaired identity]\label{thm:identity}
Let $g:T\to C$ be Borel measurable. Suppose every profile is $L$-Lipschitz and differentiable at each interior type. Suppose also that $V(s)=g(s)(s)$ is continuous. Put $D(s)=g(s)'(s)$ in the interior, with endpoint values zero. For $0<r<t<1$, the shifted integral \eqref{eq:J}, interpreted as $\int_r^t g(s+h)(s)\,ds$, is well-defined near zero and
\begin{equation}\label{eq:identity}
 J_{r,t}'(0)=V(t)-V(r)-\int_r^t D(s)\,ds.
\end{equation}
\end{theorem}
\begin{proof}
Proposition~\ref{prop:measeval} gives measurable composites. Since $V$ is bounded and $|g(s+h)(s)-V(s+h)|\le L|h|$, the shifted payoffs are integrable near zero shift. Take the measurable backward profile quotients at steps $1/n$ and set them to zero where the step leaves $T$. They converge pointwise to $D$ in the interior. Thus $D$ is measurable and $|D|\le L$.

Change variables $u=s+h$ and set
\[
 q_h(u)=\frac{g(u)(u-h)-V(u)}h.
\]
For small nonzero $h$,
\[
 \frac{J_{r,t}(h)-J_{r,t}(0)}h
 =\frac{\int_{r+h}^{t+h}V(u)\,du-\int_r^tV(u)\,du}h
   +\int_{r+h}^{t+h}q_h(u)\,du.
\]
Since $V$ is continuous, the first term tends to $V(t)-V(r)$. Choose a compact interior interval containing all shifted intervals for sufficiently small shifts. There, $q_h$ is measurable, $|q_h|\le L$, and $q_h(u)\to-D(u)$. Hence $\ind_{[r+h,t+h]}q_h\to-\ind_{[r,t]}D$ almost everywhere. Dominated convergence gives the second term's limit and the two-sided derivative.
\end{proof}

\begin{corollary}[Converse on the repaired domain]\label{cor:converse}
Under Theorem~\ref{thm:identity}, the outer first-order condition on every interior interval is equivalent to the envelope formula on those intervals. The identity then extends to the endpoints and implies absolute continuity of $V$.
\end{corollary}
\begin{proof}
Equation~\eqref{eq:identity} gives the equivalence. Continuity of $V$ and $|D|\le L$ extend it to endpoints, representing $V$ as a constant plus an indefinite integral of an integrable function.
\end{proof}

\paragraph{The repaired domain.}
The theorem establishes integrability of $D$. The outer first-order condition then forces $V$ to be absolutely continuous. The repair covers measurable profile paths with a common Lipschitz bound and continuous $V$.

\paragraph{What integrability alone repairs.}
Require $s\mapsto f(X(s+h),s)$ to be Lebesgue integrable on every interior interval for all sufficiently small admissible shifts. This makes $J_{r,t}$ well-defined near zero and excludes the decision rule in Theorem~\ref{thm:counter}. The four defects in Section~\ref{sec:scope} persist: the approximation obstruction is topological, and the other three witnesses have finite integrals. The spike disproves the auxiliary implication from uniform integrability to absolute continuity.

\paragraph{Induced structure and admissibility.}
\citet[Section~1]{Sinander2022} says the choice set ``need not have any structure'' and has ``no linear or topological structure''. The payoff assumptions induce a supremum metric on payoff-equivalence classes and hence a topology. The same construction gives a pseudometric on action labels. Uniform equicontinuity and bounded diagonal values give the selected profiles compact closure (Appendix~\ref{app:representation}). The payoffs supply this structure directly.

Proposition~\ref{prop:compactexample} separates compactness from measurability. Its compact metric action space and jointly continuous payoffs admit an everywhere optimal decision rule with $V=D=0$ and undefined shifted integrals. Shifted-payoff integrability excludes decision rules admitted by the basic assumptions. The outer first-order condition is therefore undefined on part of its claimed domain \citep[Section~1]{Sinander2022}.

\section{Four failures in the published argument}\label{sec:scope}
Appendix~\ref{app:dependency} traces the affected proof steps. Appendix~\ref{app:audit-witnesses} proves the following four failures.

\paragraph{Absolute continuity of an arbitrary value function.}
For $f(x,t)=x$ on $\{0,1\}$ and $X(t)=\ind_{\{1/2\}}(t)$, every shifted integral is zero and the imitation quotients are uniformly integrable, yet $V=X$ is discontinuous. At $1/2$, the envelope formula normalized at zero has sides $1$ and $0$. This refutes Lemma~2(ii)$\Rightarrow$(i), the corresponding implication in Lemma~4, and the weakening in Appendix~A.7.

\paragraph{The topology used for approximation.}
Four strict order rays isolate every point of coordinatewise ordered $\R^2$. The ambient topology and its inherited chain topologies are discrete. Thus $Y(t)=(t,0)$ admits no endpoint-preserving continuous approximation from $[0,1]$. This refutes the approximation lemma and invalidates Step~2 of the implementability proof.

\paragraph{The literal strict outer Spence--Mirrlees condition.}
Fix a nonempty outcome space with continuous fixed-outcome/payment type profiles. Constant allocation and payment paths are weakly increasing; their shifted integrals exist and their outer derivatives are zero. They violate the implication $q(n)\ge0\Rightarrow q(n')>0$ for $n<n'$ in Definition~7. The universal strict outer Spence--Mirrlees condition is therefore impossible in this environment, including on integrable paths.

\paragraph{Uniform convergence in the information application.}
With binary posterior space $[0,1]$ and prior $p=1/2$, let
\[
 y=\delta_p,\qquad y_n=\tfrac12\delta_{p-\varepsilon_n}
                 +\tfrac12\delta_{p+\varepsilon_n},
 \qquad \varepsilon_n=\frac1{4(n+1)}.
\]
These laws form a Blackwell chain converging to $y$ in the full ambient strict-ray topology and its inherited chain topology. The supremum discrepancy over differences $w=v^+-v^-$ of continuous convex functions with $|w|\le1$ equals $2$ for every $n$. Every integral is finite. This refutes Supplement Lemma~S.2. Uniform convergence holds over normalized continuous \emph{convex} tests. Continuous, convex posterior payoffs with a common type-Lipschitz bound then give joint continuity of expected payoffs and their continuous monetary aggregations. Appendix~\ref{app:audit-dc-tests} proves this repair for binary states with prior $1/2$.

\paragraph{Scope of the conclusions.}
The conclusions have the following scope. The point spike is excluded by the main equivalence's explicit absolute-continuity premise; Lemma~3 derives absolute continuity from optimality, neither the main theorem nor the implementability theorem uses Appendix~A.7, and the forward envelope conclusion of \citet{MilgromSegal2002} remains valid. The approximation counterexample invalidates the published proof step without settling the implementability conclusion; a repair through the intrinsic chain topology also requires continuity of preferences in that topology. The strict-condition counterexample concerns Definition~7, not the nonstrict outer Spence--Mirrlees condition or classical strict single-crossing. The measurable-profile repair is sufficient: necessity of profile measurability, extension to full absolute equicontinuity, and whether shifted-payoff integrability alone repairs the main equivalence remain open. The information-continuity repair covers binary states with prior one half; the general finite-state application and the separate approximation and strictness defects require further arguments. No necessity of Standard Borel actions or exclusion of nonseparable models is established. No topology on action labels is prescribed, no endpoint derivative is assumed, and ``outer'' does not mean outer integration.

\appendix
\section{Payoff representation and compactness}\label{app:representation}\subsection{Measurability criteria}
Put $C=C(T,\R)$ with its supremum norm. Whenever fixed-action profiles are continuous, define
\[
 \Phi(x)=f(x,\cdot),\qquad g(s)=\Phi(X(s)),\qquad
 \G=\{g(s):s\in T\}.
\]
Equality under $\Phi$ defines payoff equivalence; the map identifies the resulting quotient with its image. No topology on action labels is assumed.

\begin{proposition}[Measurable evaluation]\label{prop:measeval}
Let $(S,\Sigma)$ be any measurable space. If $p:S\to C$ and $\tau:S\to T$ are measurable for the respective Borel structures, then $s\mapsto p(s)(\tau(s))$ is measurable. Consequently, if $g:T\to C$ is Borel measurable and $\sigma,\tau:S\to T$ are measurable into the Borel sigma algebra of $T$, then $s\mapsto g(\sigma(s))(\tau(s))$ is measurable. If its absolute value is bounded on a measurable set of finite measure, it is integrable there.
\end{proposition}
\begin{proof}
Evaluation $C\times T\to\R$, $(p,t)\mapsto p(t)$, is continuous by the triangle inequality, supremum-norm convergence, and continuity of the limiting profile. Since $C([0,1])$ and $[0,1]$ are separable metric spaces, their product Borel sigma algebra equals the product sigma algebra. Compose evaluation with the measurable pair $(p,\tau)$ or $(g\circ\sigma,\tau)$, then apply bounded integrability on a finite-measure set.
\end{proof}

\begin{theorem}[Countable tests on a compact family]\label{thm:tests}
Let $K\subset C$ be compact and let $(q_n)_{n\ge1}$ have dense range in $T$. For any measurable space $S$ and map $g:S\to K$,
\[
 g\text{ is Borel measurable}\quad\Longleftrightarrow\quad
 s\mapsto g(s)(q_n)\text{ is measurable for every }n.
\]
\end{theorem}
\begin{proof}
The evaluation map $e:K\to\R^{\mathbb N}$, $e(p)=(p(q_n))_n$, is continuous for the product topology and injective by density. Compactness and Hausdorffness make it a homeomorphism onto its closed image, with measurable inverse. Thus $e\circ g$ is measurable exactly when its coordinates are measurable, proving the equivalence.
\end{proof}

\begin{proposition}[An action-space alternative]\label{prop:caratheodory}
Suppose $\X$ carries any sigma algebra, $f(x,\cdot)$ is continuous, and $f(\cdot,t)$ is measurable for each $t$. If a chosen rule $X$ is measurable, its payoff evaluated along any measurable type path is measurable. No Standard Borel or separability assumption on $\X$ is required.
\end{proposition}
\begin{proof}
For Carath\'eodory measurability, approximate the identity on the separable metric type interval by countably valued measurable maps. Continuity in type gives joint measurability by pointwise convergence; compose with the selected action and type paths.
\end{proof}

\subsection{Compact profiles from bounded diagonal payoffs}
We cannot infer measurability of the selected profile path from compactness alone.

\begin{theorem}[Anchored compactness]\label{thm:ascoli}
Suppose the family $\{g(s):s\in T\}$ is uniformly equicontinuous and
\[
 |g(s)(s)|\le M\quad(s\in T)
\]
for some finite $M$. Then this family is uniformly bounded, and $K=\overline\G$ is compact in $C$. In particular, a continuous diagonal value suffices for the bound.
\end{theorem}
\begin{proof}
Choose $\delta>0$ such that $|p(u)-p(v)|<1$ for every $p\in\G$ whenever $|u-v|<\delta$, and an integer $N$ with $1/N<\delta$. Join any two points of $T$ by $N$ equal increments shorter than $\delta$ to obtain $|p(u)-p(v)|\le N$. For $p=g(s)$, the anchor bound $|p(s)|\le M$ gives $|p(u)|\le M+N$ for every $u$. Arzel\`a--Ascoli gives compact closure. A continuous diagonal is bounded on compact $T$.
\end{proof}

The domain matters here. If a compact domain is disconnected, equicontinuity and a bounded moving anchor may still leave the family without a uniform bound. A shared $L$-Lipschitz bound on $T$ gives $\norm{g(s)}_\infty\le M+L$.

\begin{corollary}[Compact convexification]\label{cor:convex}
Under Theorem~\ref{thm:ascoli}, the closed convex hull of $\G$ in $C$ is compact and convex.
\end{corollary}
\begin{proof}
Convex combinations of a finite $\varepsilon$-net for $\G$ approximate those from $\G$ within $\varepsilon$. The finite net's convex hull is compact and has a finite $\varepsilon$-net, so the convex hull of $\G$ is totally bounded. Completeness of $C$ makes its closure compact; convexity is preserved under closure.
\end{proof}

The corollary applies to lotteries if they are feasible and yield the corresponding average payoff profiles. Convexification is done in the space of profiles: it neither imposes convexity in the space of actions nor gives classical differentiability of a decision rule. Measurability of $g$ remains a distinct requirement. Proposition~\ref{prop:compactexample} shows the gap within the compact family delivered by Theorem~\ref{thm:ascoli}. The compact closure $K$ is standard Borel; a subset $\G$ of it need not be Borel.

Continuous profiles, uniform equicontinuity, and bounded implemented values imply compact closure of the selected profiles in both forward and converse envelope settings. This representation allows us to state and check path measurability without assuming a topology on action labels. The counterexample shows that shifted integrals need an admissibility restriction even when the selected profile family has compact closure. Such a restriction does not follow from the induced topology.

\FloatBarrier
\section{Proof dependencies and assessed scope}\label{app:dependency}
For the proof maps and tables, we keep the numbering in the article \citep{Sinander2022} and online supplement \citep{Sinander2022supp}. Each arrow marks a result used in a published proof. The tables spell out the abbreviated hypotheses and show where stronger premises make a generally false lemma valid. We prove the additional counterexamples and explain their scope in Appendix~\ref{app:audit-witnesses}. Their Lean certificates appear in Appendix~\ref{app:formal}. Only the results listed there are covered by the formalization.

\subsection{Overview of affected claims}\label{app:audit-overview}
\begin{figure}[htbp]
\centering
\begin{tikzpicture}
\node[audit/node] (mB) at (-5,0) {Basic payoff assumptions};
\node[audit/node] (mL1) at (-5,-1.45) {Lemma 1\\Profile regularity under the basic assumptions};
\node[audit/node] (mL3) at (-5,-3.05) {Lemma 3\\Optimality \(\Rightarrow V\in AC\)};
\node[audit/qualified] (mNec) at (-5,-4.75) {Necessity lemma\\AC conclusion valid;\\outer condition affected};
\node[audit/refuted] (mId) at (0,0) {Identity lemma\\Shifted-integral existence\\is not guaranteed};
\node[audit/qualified] (mMain) at (0,-2.2) {Main equivalence\\\(E\Longleftrightarrow AC+O\)\\Converse needs a domain condition};
\node[audit/node] (mForward) at (0,-4.75) {Forward envelope conclusion\\Optimality \(\Rightarrow E\)\\Independently valid};
\node[audit/refuted] (mL2) at (5,0) {Lemma 2, reverse direction\\\(UI(\chi)\Rightarrow AC\)\\Refuted by a point spike};
\node[audit/refuted] (mL4) at (5,-2.2) {Lemma 4(ii)\\Unrestricted equivalence\\inherits the defect};
\node[audit/refuted] (mWeak) at (5,-4.75) {A.7: weakened classical claim\\Refuted side branch};
\draw[audit/edge] (mB) -- (mL1);
\draw[audit/edge] (mL1) -- (mL3);
\draw[audit/edge] (mL3) -- (mNec);
\draw[audit/edge] (mId) -- (mMain);
\draw[audit/edge] (mMain) -- (mForward);
\draw[audit/edge] (mNec) -- (mForward);
\draw[audit/edge] (mL2) -- (mL4);
\draw[audit/edge] (mL4) -- (mWeak);
\end{tikzpicture}
\caption{Selected proof paths and counterexample scope.
\(E\) is the envelope formula, \(O\) the outer first-order condition,
and \(UI(\chi)\) uniform integrability of shifted payoff quotients.
Arrows record published dependencies, not propagation of falsity.
Lemma 3 gives absolute continuity from optimality; the main theorem does
not require Lemma 2's reverse direction. The A.7 weakening is a terminal
side claim. Lemma 4(i), the housekeeping lemma, the unaffected classical
special case, and further inputs appear in Figure~\ref{fig:audit-core}.}
\label{fig:audit-main}
\end{figure}
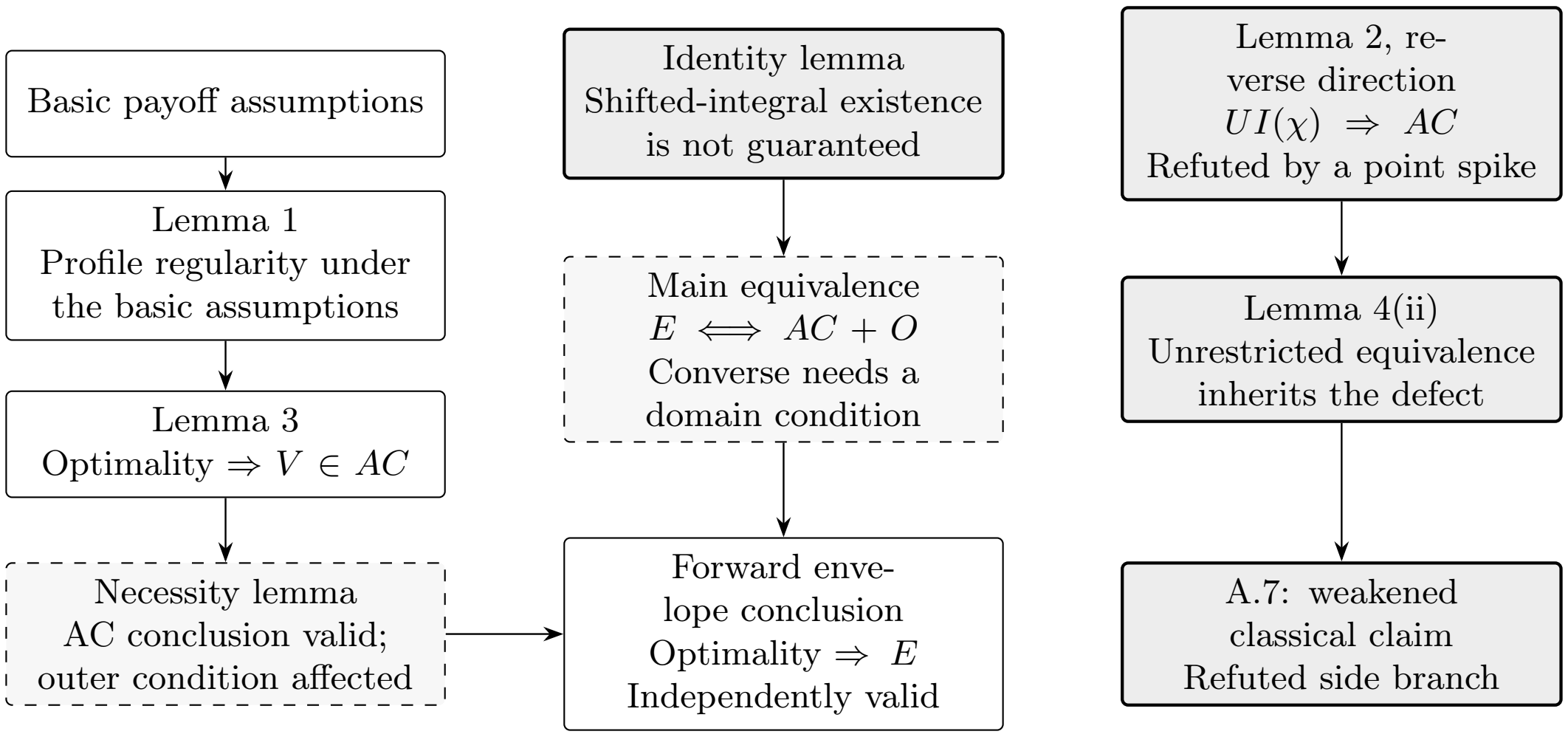

A selection of proof paths is summarized in Figure~\ref{fig:audit-main}, and Table~\ref{tab:audit-impact} shows each objection's target and established impact. Full maps and tables for individual nodes follow.

\begin{table}[htbp]
\centering
\small
\caption{Affected claims and the limits of each counterexample}
\label{tab:audit-impact}
\renewcommand{\arraystretch}{1.16}
\begin{tabularx}{\linewidth}{@{}>{\raggedright\arraybackslash}p{0.20\linewidth}>{\raggedright\arraybackslash}X>{\raggedright\arraybackslash}X@{}}
\toprule
Issue & Direct target in the original paper & Established impact \\
\midrule
Measurability of deviations & Lemma~2(i)$\Rightarrow$(ii), Identity Lemma, Necessity Lemma, main converse & An optimal decision rule satisfies the envelope formula with undefined shifted Lebesgue integrals. Theorem~\ref{thm:identity} restores the identity for measurable profiles with a common Lipschitz bound and continuous value function. \\
Pointwise continuity & Lemma~2(ii)$\Rightarrow$(i), Lemma~4(ii), Appendix~A.7's weakening & All deviation integrals exist, but the envelope formula requires $1=0$. The main theorem's AC premise excludes the example. \\
Topology of chains & Approximation Lemma, proved in Supplement~S.3 & The continuous approximation need not exist, invalidating the general implementability proof's approximation step without refuting its conclusion. \\
Uniformity over convex differences & Supplementary Lemma~S.2 & The asserted vanishing supremum equals $2$. Preference continuity is proved independently for binary states with prior $1/2$ and a common type-Lipschitz bound. \\
Strict outer Spence--Mirrlees condition & Definition~7 and footnote~17 & Constant allocation and payment paths violate the literal strict condition; strict applications require a revised, nonvacuous premise. \\
\bottomrule
\end{tabularx}
\end{table}
\FloatBarrier

\subsection{Core theory}
\label{sec:audit-core-tables}

\paragraph{Notation.}
Types are in $[0,1]$, and integrals are ordinary Lebesgue integrals. Write
\[
 \begin{aligned}
 V(t)&=f(X(t),t),& D(t)&=f_2(X(t),t),\\
 \chi_h(s)&=\frac{f(X(s+h),s)-V(s)}{h},&
 J_{r,t}(h)&=\int_r^t f(X(s+h),s)\,ds.
 \end{aligned}
\]
$B$ denotes the basic assumptions: each $f(x,\cdot)$ is differentiable, and the actual family $\Phi_h(s)=\sup_x|(f(x,s+h)-f(x,s))/h|$ is uniformly integrable. $C$ denotes the classical assumptions: a convex finite-dimensional action set, an existing bounded action derivative, and a Lipschitz rule $X$. $E$ is the pointwise integral envelope formula (Definition~2). $O$ is $J'_{r,t}(0)=0$ on every interior interval (Definition~4). $F$ requires the imitation derivative to exist and be zero almost everywhere (Definition~3). AC means absolute continuity. UI requires membership in $L^1$, including measurability, and uniform absolute continuity of the integrals (Definition~9). The \emph{quadratic example} has $V=D=0$ and nonmeasurable shifted payoffs. The \emph{spike example} is $f(x,t)=x$, $X(t)=\mathbf 1_{\{1/2\}}(t)$.

\begin{figure}[p]
\centering
\begin{tikzpicture}[y=1.2cm]
\node[audit/node] (cB) at (-5,0) {Basic assumptions \(B\)};
\node[audit/node] (cBg) at (0,0) {FTC; Vitali;\\AC--UI for continuous functions};
\node[audit/node] (cL1) at (-5,-1.55) {Lemma 1\\Profile regularity\\Valid under \(B\)};
\node[audit/refuted] (cL2) at (0,-1.55) {Lemma 2\\\(AC\Longleftrightarrow UI(\chi)\)\\Both unrestricted directions fail};
\node[audit/node] (cOpt) at (-5,-3.1) {Optimal decision rule \(X\)};
\node[audit/refuted] (cFn) at (0,-3.1) {Footnote 34\\Claimed integrability\\of shifted payoffs};
\node[audit/refuted] (cId) at (5,-3.1) {Identity lemma\\Missing shifted-integral\\domain condition};
\node[audit/node] (cL3) at (-5,-4.8) {Lemma 3\\Optimality \(\Rightarrow V\in AC\)\\Valid under \(B\)};
\node[audit/qualified] (cNec) at (0,-6.15) {Necessity lemma\\AC valid; unrestricted\\outer condition affected};
\node[audit/node] (cL4a) at (5,-6.15) {Lemma 4(i)\\\(B+C\Rightarrow UI(\chi)\)\\Valid classical special case};
\node[audit/node] (cMS) at (-5,-7.8) {Forward envelope conclusion\\Optimality \(\Rightarrow E\)\\Independently valid};
\node[audit/qualified] (cMain) at (0,-7.8) {Main theorem\\\(E\Longleftrightarrow AC+O\)\\Converse domain affected};
\node[audit/node] (cHK) at (5,-7.8) {Housekeeping lemma\\Under \(B+C\): \(O\Longleftrightarrow F\)};
\node[audit/refuted] (cWeak) at (-5,-9.6) {A.7: weakened classical claim\\Refuted by the point spike\\Terminal side claim};
\node[audit/refuted] (cL4b) at (0,-9.6) {Lemma 4(ii)\\Unrestricted equivalence\\Refuted};
\node[audit/node] (cClass) at (5,-9.6) {Classical envelope and converse\\Under \(B+C\): \(F\Longleftrightarrow E\)};
\draw[audit/edge] (cB) -- (cL1);
\draw[audit/edge] (cBg.west) -- (-2.35,0) |- (cL1.east);
\draw[audit/edge] (cBg) -- (cL2);
\draw[audit/edge] (cBg.east) -| (cId.north);
\draw[audit/edge] (cBg.north) -- (0,0.85) -- (7.45,0.85) |- (cHK.east);
\draw[audit/edge] (cL1.west) -- (-7.35,-1.55) |- (cL3.west);
\draw[audit/edge] (cOpt) -- (cL3);
\draw[audit/edge] (cL2) -- (cFn);
\draw[audit/edge] (cL2.south west) -- (-2.6,-2.35) -- (-2.6,-0.75) -- (-7.55,-0.75) -- (-7.55,-10.65) -| (cL4b.south);
\draw[audit/edge] (cFn) -- (cNec);
\draw[audit/edge] (cL3.east) -- (-2.5,-4.8) |- (cNec.west);
\draw[audit/edge] (cId.south) -- (5,-4.45) -- (2.6,-4.45) |- (cNec.east);
\draw[audit/edge] (cId.west) -- (2.35,-3.1) |- (cMain.east);
\draw[audit/edge] (cNec.south west) -- (cMS.north east);
\draw[audit/edge] (cMain) -- (cMS);
\draw[audit/edge] (cL4a) -- (cHK);
\draw[audit/edge] (cL4a.south west) -- (2.85,-6.95) -- (2.85,-8.7) -- (cClass.north west);
\draw[audit/edge] (cL4b) -- (cClass);
\draw[audit/edge] (cL4b) -- (cWeak);
\end{tikzpicture}
\caption{Full core-theory dependencies, with published numbering.
\(B\) denotes the basic assumptions, \(C\) the classical assumptions, and
\(F\) the classical first-order condition. Arrows record cited proof inputs:
the unrestricted Lemma 4(ii) enters the published classical argument,
whose conclusion remains valid under \(B+C\). The A.7 weakening has no
outgoing arrow to either major theorem. Shaded boxes mark claims refuted
in their stated generality; dashed boxes mark conclusions requiring a
domain qualification or a different proof.}
\label{fig:audit-core}
\end{figure}
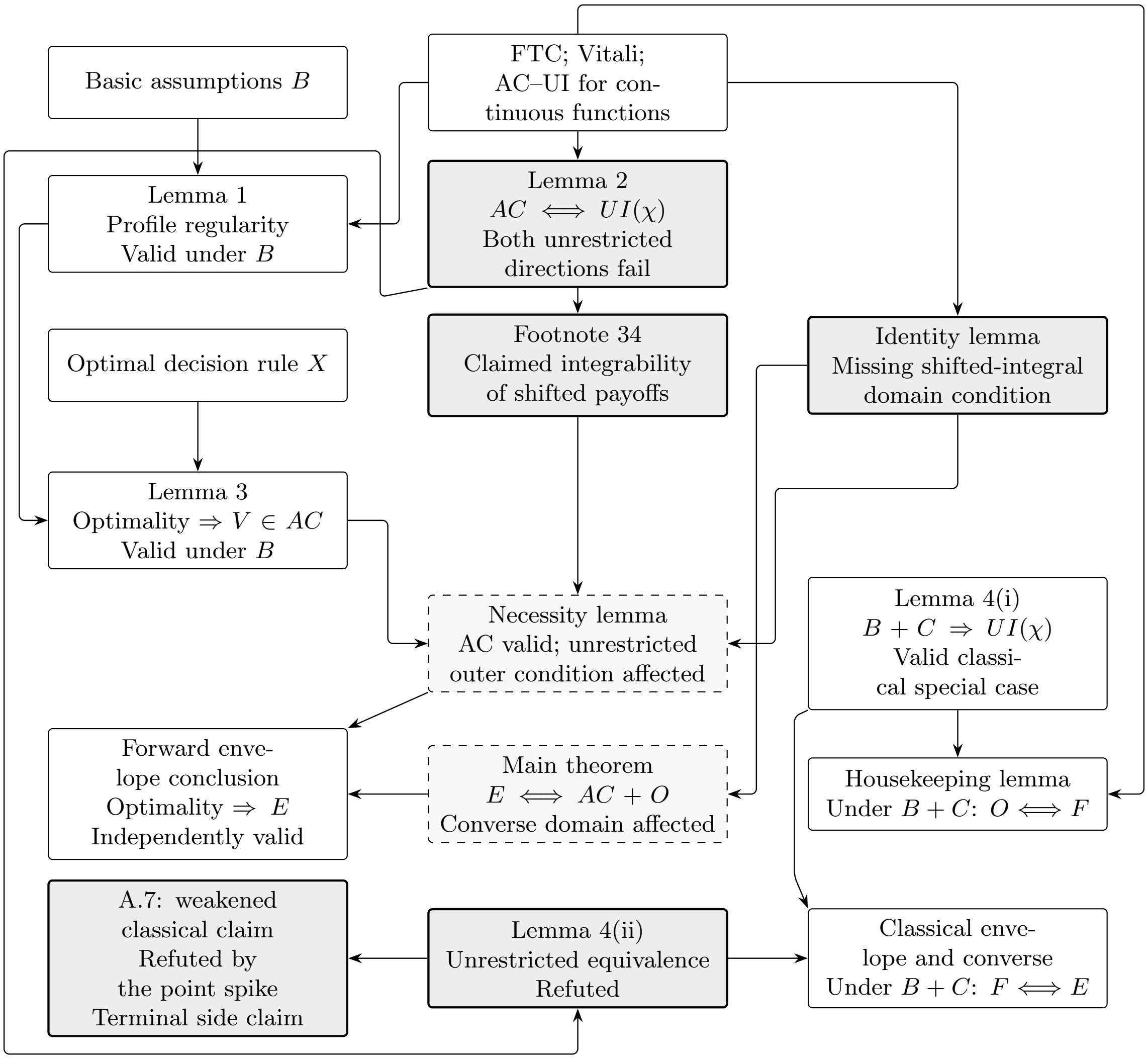
\FloatBarrier

\begingroup
\small
\setlength{\tabcolsep}{3pt}
\renewcommand{\arraystretch}{1.14}
\begin{longtable}{@{}>{\raggedright\arraybackslash}p{2.60cm}>{\raggedright\arraybackslash}p{6.30cm}>{\raggedright\arraybackslash}p{6.45cm}@{}}
\caption{Core theory: assumptions, conclusions, and assessed scope.}
\label{tab:dependency-core-full}\\
\toprule
Node & Assumptions and conclusion & Assessment \\
\midrule
\endfirsthead
\multicolumn{3}{@{}l}{\textit{Table \thetable\ continued}}\\
\toprule
Node & Assumptions and conclusion & Assessment \\
\midrule
\endhead
\midrule
\multicolumn{3}{r@{}}{\textit{Continued on next page}}\\
\endfoot
\bottomrule
\endlastfoot
FTC\par A.1
& $V\in\mathrm{AC}$ if and only if $V(t)=V(0)+\int_0^t g$ for some $g\in L^1$.
& \textbf{Standard theorem.} The representation holds at every type and need not survive an arbitrary almost-everywhere modification. \\
Vitali\par A.1
& A UI family of measurable, integrable functions converges almost everywhere: the limit is integrable and the integrals converge.
& \textbf{Standard theorem.} Measurability is required; domination alone does not imply it. \\
AC--UI\par A.1
& For a \emph{continuous} $V$, absolute continuity is equivalent to UI of its divided differences.
& \textbf{Standard theorem requiring continuity} of the specified pointwise representative. \\
Lemma 1\par A.2
& An absolutely equicontinuous family has absolutely continuous profiles and is uniformly equicontinuous.
& \textbf{Valid within $B$.} Differentiability supplies the profile continuity omitted from the standalone wording, which a singleton spike family refutes. \\
Lemma 3\par A.5
& Absolute equicontinuity and optimality of $X$ imply $V\in\mathrm{AC}$.
& \textbf{Valid within $B$.} Optimality gives continuity and the required value-difference bounds. Outside $B$, profile continuity is missing as in Lemma~1. \\
Lemma 2\par A.4, (i)$\Rightarrow$(ii)
& $B$ and $V\in\mathrm{AC}$ imply UI of $\{\chi_h\}$.
& \textbf{Counterexample.} The quadratic example has $V=0$ and nonmeasurable quotients at every relevant nonzero shift. \\
Lemma 2\par A.4, (ii)$\Rightarrow$(i)
& $B$ and UI of $\{\chi_h\}$ imply $V\in\mathrm{AC}$.
& \textbf{Counterexample.} The spike has integrable, UI quotients of zero $L^1$ norm but discontinuous $V$. \\
Footnote 34\par A.5
& Continuous $V$ and the forward direction of Lemma~2 imply integrability of the shifted payoffs.
& \textbf{Counterexample to integrability.} The paper derives integrability from the failed forward implication rather than assuming it. \\
Identity Lemma\par \S3.2; A.3
& $B$ and $V\in\mathrm{AC}$ imply that both sides of
$J'_{r,t}(0)=V(t)-V(r)-\int_r^t D$ are defined and equal.
& \textbf{Counterexample to well-definedness.} Shifted-integrand measurability is not ensured: the proof infers UI from integrable bounds without establishing measurability. \\
Necessity Lemma\par \S3.1; A.5
& $B$ and optimality of $X$ imply $V\in\mathrm{AC}$ and $O$.
& \textbf{Mixed scope.} AC is valid within $B$; the quadratic example defeats unconditional well-definedness of $O$. \\
Main theorem\par \S3.2, (i)$\Rightarrow$(ii)
& $B$, $V\in\mathrm{AC}$, and $O$ imply $E$.
& \textbf{Valid with the ordinary domain of $O$.} The proof must explicitly use the integrability supplied by $J$'s existence near zero, which $O$ already requires. \\
Main theorem\par \S3.2, (ii)$\Rightarrow$(i)
& $B$ and $E$ imply $V\in\mathrm{AC}$ and $O$.
& \textbf{Counterexample to unrestricted $E\Rightarrow O$.} $E$ implies AC but not shifted-integral existence. \\
Milgrom--Segal-type implication\par \S2.1
& $B$ and optimality of $X$ imply $E$.
& \textbf{Independently valid within $B$.} Lemma~3, optimality derivative bounds, and FTC suffice; the paper's route through $O$ has a domain gap. \\
Lemma 4(i)\par A.6
& $B+C$ imply UI of $\{\chi_h\}$.
& \textbf{Valid within $B+C$.} The classical assumptions supply measurability and a common bound. \\
Lemma 4(ii)\par A.6
& Under $B$, UI and almost-everywhere convergence of $\chi_h$ are equivalent to $V\in\mathrm{AC}$ and almost-everywhere existence of the imitation derivative.
& \textbf{Counterexamples in both directions.} The spike defeats (a)$\Rightarrow$(b); the quadratic example defeats (b)$\Rightarrow$(a), although its imitation derivative vanishes throughout the interior. \\
Housekeeping Lemma\par \S3.1
& $B+C$ imply $O\iff F$.
& \textbf{Valid within $B+C$.} Lemma~4(i) and Vitali justify interchanging differentiation and integration. \\
Classical envelope and converse\par \S2.2; A.7
& $B+C$ imply $F\iff E$.
& \textbf{Valid within $B+C$.} These assumptions exclude both counterexamples; the false unrestricted auxiliary equivalence does not refute this restricted conclusion. \\
Weakening claim\par A.7, final paragraph
& Replace $C$ by UI and almost-everywhere convergence of the deviation quotients, retaining $F\iff E$.
& \textbf{Counterexample.} The spike satisfies $F$ but not $E$, with all integrals defined. This extension is not upstream of the main or implementability theorem. \\
\end{longtable}
\endgroup
\FloatBarrier

\subsection{Mechanism design}
\label{sec:audit-mechanism-tables}

\paragraph{Notation.}
$A_0$ requires a partially ordered outcome set $\mathcal Y$, real payments, and $f(y,\cdot,t)$ strictly decreasing and onto $\mathbb R$. $R_Y$ means that the outcome space is order-dense-in-itself, countably chain-complete, and chain-separable (Definition~5). The countable order-dense set may lie in the ambient space. $R_f$ denotes the payoff regularity in Definition~6: $f_3$ exists and is bounded, its payment sections are continuous, and $f$ is jointly continuous on each chain times payments and types. Each chain has the subspace topology inherited from the ambient strict-order-ray topology. $SM$ and $SM^+$ are the outer Spence--Mirrlees condition and its strict version (Definition~7), with ``increasing'' understood to mean weakly increasing. Since these conditions quantify over arbitrary payment rules, they need an integral-domain qualification. IC means $f(Y(t),P(t),t)\geq f(Y(r),P(r),t)$ for all reports $r$ and types $t$. Implementability means that such a payment rule exists.

The \emph{information primitives} below consist of a finite state space, a common interior prior, and Borel distributions of posteriors with that mean. Posterior value $v(\mu,t)$ has a bounded type derivative continuous in $\mu$, and $f(y,p,t)=g(\int v(\mu,t)\,dy,p)$. Here $g$ is jointly continuous, $g_1$ is bounded with continuous payment sections, and $g(v,\cdot)$ is strictly decreasing and onto. Under the literal definition, the premise $SM^+$ is empty in a nonempty regular environment. Constant allocation and payment rules have zero outer marginal gain at every admissible displacement, which violates strict single-crossing.

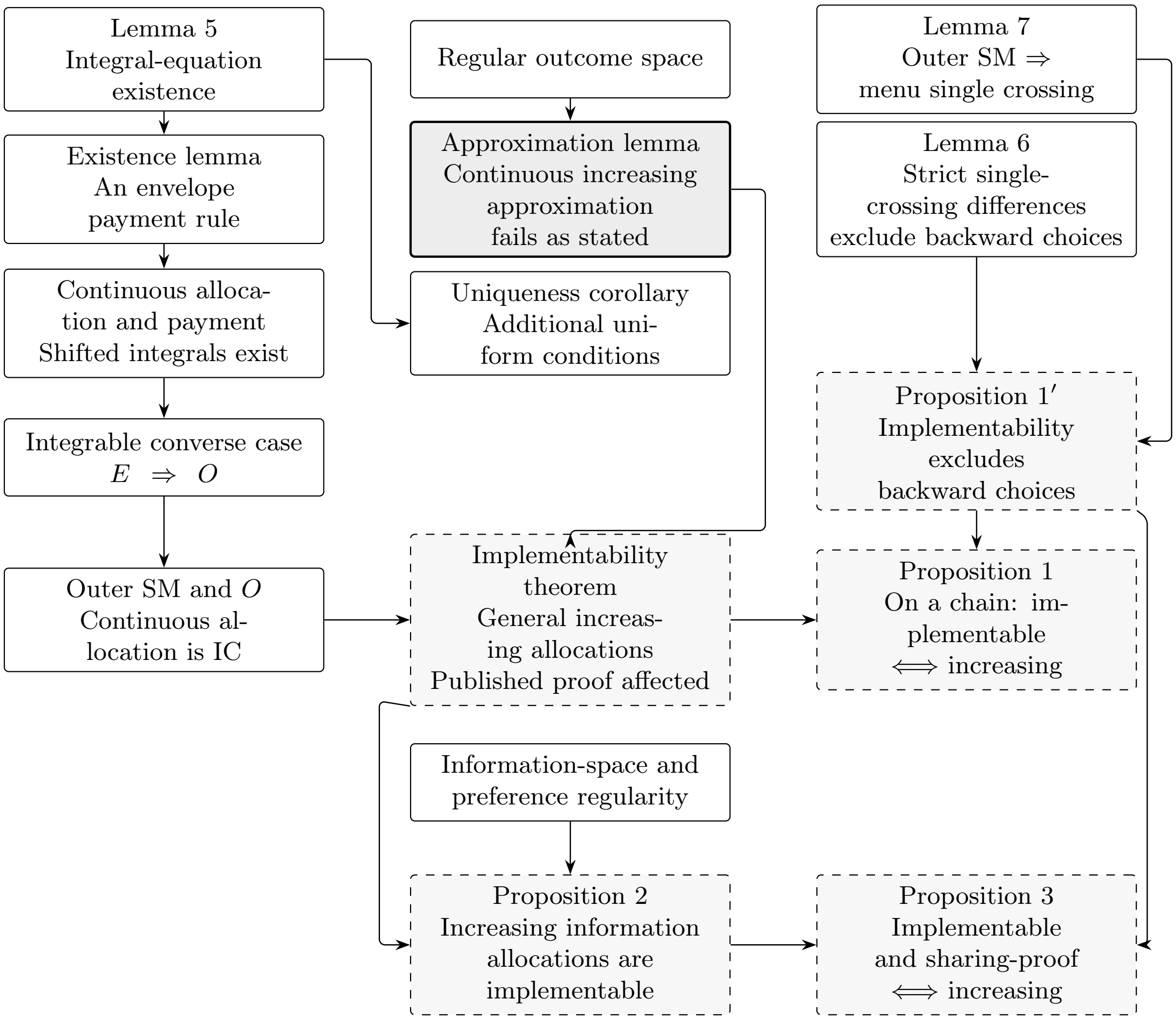
\begin{figure}[p]
\centering
\begin{tikzpicture}
\node[audit/node] (aODE) at (-5,0) {Lemma 5\\Integral-equation existence};
\node[audit/node] (aRY) at (0,0) {Regular outcome space};
\node[audit/node] (aL7) at (5,0) {Lemma 7\\Outer SM \(\Rightarrow\)\\menu single crossing};
\node[audit/node] (aEx) at (-5,-1.6) {Existence lemma\\An envelope payment rule};
\node[audit/refuted] (aAp) at (0,-1.6) {Approximation lemma\\Continuous increasing\\approximation fails as stated};
\node[audit/node] (aL6) at (5,-1.6) {Lemma 6\\Strict single-crossing differences\\exclude backward choices};
\node[audit/node] (aCont) at (-5,-3.25) {Continuous allocation and payment\\Shifted integrals exist};
\node[audit/node] (aUn) at (0,-3.25) {Uniqueness corollary\\Additional uniform conditions};
\node[audit/node] (aCE) at (-5,-4.9) {Integrable converse case\\\(E\Rightarrow O\)};
\node[audit/qualified] (aP1p) at (5,-4.7) {Proposition \(1'\)\\Implementability excludes\\backward choices};
\node[audit/node] (aCIC) at (-5,-6.9) {Outer SM and \(O\)\\Continuous allocation is IC};
\node[audit/qualified] (aImp) at (0,-6.9) {Implementability theorem\\General increasing allocations\\Published proof affected};
\node[audit/qualified] (aP1) at (5,-6.9) {Proposition 1\\On a chain: implementable\\\(\Longleftrightarrow\) increasing};
\node[audit/node] (aInfo) at (0,-8.9) {Information-space and\\preference regularity};
\node[audit/qualified] (aP2) at (0,-10.9) {Proposition 2\\Increasing information\\allocations are implementable};
\node[audit/qualified] (aP3) at (5,-10.9) {Proposition 3\\Implementable and sharing-proof\\\(\Longleftrightarrow\) increasing};
\draw[audit/edge] (aODE) -- (aEx);
\draw[audit/edge] (aODE.east) -- (-2.45,0) |- (aUn.west);
\draw[audit/edge] (aEx) -- (aCont);
\draw[audit/edge] (aCont) -- (aCE);
\draw[audit/edge] (aCE) -- (aCIC);
\draw[audit/edge] (aRY) -- (aAp);
\draw[audit/edge] (aAp.east) -- (2.4,-1.6) -- (2.4,-5.8) -- (0,-5.8) -- (aImp.north);
\draw[audit/edge] (aCIC) -- (aImp);
\draw[audit/edge] (aL7.east) -- (7.4,0) |- (aP1p.east);
\draw[audit/edge] (aL6) -- (aP1p);
\draw[audit/edge] (aImp) -- (aP1);
\draw[audit/edge] (aP1p) -- (aP1);
\draw[audit/edge] (aInfo) -- (aP2);
\draw[audit/edge] (aImp.south west) -- (-2.35,-7.9) |- (aP2.west);
\draw[audit/edge] (aP2) -- (aP3);
\draw[audit/edge] (aP1p.south east) -- (7.1,-5.65) |- (aP3.east);
\end{tikzpicture}
\caption{Application dependencies. Arrows record the published proof route,
not refutations of final implementability conclusions. Continuous mechanisms
supply the repaired converse's integrability; the published passage to
general increasing allocations uses the false approximation lemma.
Separately, constant allocation and payment rules give zero marginal gain, violating the literal \emph{strict}
outer Spence--Mirrlees condition. This affects Lemma 7's strict version and
Propositions \(1',1,2,3\)'s premises, without refuting Lemma 6's usual strict
single-crossing argument. The uniqueness corollary is an optional side result.}
\label{fig:audit-application}
\end{figure}
\FloatBarrier

\begingroup
\small
\setlength{\tabcolsep}{3pt}
\renewcommand{\arraystretch}{1.14}
\begin{longtable}{@{}>{\raggedright\arraybackslash}p{2.60cm}>{\raggedright\arraybackslash}p{6.30cm}>{\raggedright\arraybackslash}p{6.45cm}@{}}
\caption{Mechanism design: assumptions, conclusions, and assessed scope.}
\label{tab:dependency-mechanism-full}\\
\toprule
Node & Assumptions and conclusion & Assessment \\
\midrule
\endfirsthead
\multicolumn{3}{@{}l}{\textit{Table \thetable\ continued}}\\
\toprule
Node & Assumptions and conclusion & Assessment \\
\midrule
\endhead
\midrule
\multicolumn{3}{r@{}}{\textit{Continued on next page}}\\
\endfoot
\bottomrule
\endlastfoot
Lemma 5\par B.1.1
& $\phi(\cdot,t)$ is continuous, strictly decreasing and onto; $\psi$ is bounded with continuous payment sections; both have Borel type sections. Then a $P$ solves
$\phi(P(t),t)=k+\int_0^t\psi(P(s),s)\,ds$.
& \textbf{Supported under the stated hypotheses} by a Carath\'eodory ODE argument with explicit measurability assumptions. \\
Existence Lemma\par B.1.1
& Payment sections are continuous, strictly decreasing and onto; $f_3$ is bounded with continuous payment sections. For the given $Y$, $f(Y(t),p,t)$ and $f_3(Y(t),p,t)$ are Borel in $t$ for every fixed $p$. Then an envelope payment exists for each initial value.
& \textbf{Supported under the stated hypotheses} by substitution in Lemma~5; measurability of the selected composites is explicit. \\
Uniqueness Corollary\par B.1.1
& The existence hypotheses hold; $f_3$ is uniformly Lipschitz in payment; utility decreases with payment at least at rate $M>0$. Then the envelope payment is unique.
& \textbf{Supported under the additional hypotheses} by ODE uniqueness; the implementability theorem does not require this node. \\
Approximation Lemma\par B.1.2
& $R_Y$ and increasing $Y$ yield an order-complete, order-dense, order-separable chain containing its image and continuous increasing $Y_n\to Y$ pointwise, preserving both endpoints.
& \textbf{Counterexample under the specified topology.} S.3, Step~4 identifies intrinsic chain and inherited ambient topologies; the $\mathbb R^2$ example refutes the resulting approximation. \\
Implementability Theorem\par \S4.3; B.1.3
& $A_0+R_Y+R_f+SM$ imply that every increasing allocation is implementable.
& \textbf{Proof gap for general allocations.} Continuous allocations have the required integral domain; the passage to arbitrary allocations uses the failed approximation lemma. No counterexample to the final conclusion is established here. \\
Lemma 6\par B.2
& On partially ordered actions and parameters, strict single-crossing differences imply that optimal selections cannot strictly reverse their order.
& \textbf{Supported under the stated hypotheses} by two optimality inequalities using ordinary strict single-crossing differences, independently of the defective literal $SM^+$ premise. \\
Lemma 7\par B.2
& $R_f+SM$, or its strict version, implies the corresponding single-crossing differences under any price menu.
& \textbf{Restricted construction is well-defined:} the proof's two-level step mechanisms have defined integrals. The strict version inherits $SM^+$'s empty premise. \\
Proposition $1'$\par B.2
& $A_0+R_f+SM^+$ imply that an implementable allocation cannot strictly reverse its order.
& \textbf{Empty strict premise as written.} Lemmas~6 and~7 give the argument independently of approximation. The defect concerns $SM^+$, not the usual strict single-crossing conclusion. \\
Proposition 1\par \S4.3; B.2
& $A_0+R_Y+R_f+SM^+$, with $\mathcal Y$ itself a chain, imply implementability if and only if the allocation is increasing.
& \textbf{Empty strict premise as written.} Sufficiency uses implementability; necessity uses Proposition~$1'$. The ambient $\mathbb R^2$ counterexample does not itself refute this chain case. \\
Proposition 2\par \S4.4
& The information primitives, space and payoff regularity, and $SM^+$ imply implementability of every Blackwell-increasing information allocation.
& \textbf{Empty strict premise; affected general proof.} The result uses the implementability theorem, whose proof gap does not establish a counterexample in this information-space case. \\
Proposition 3\par \S4.4; B.3
& In the same information environment, an allocation is implementable and sharing-proof if and only if it is increasing.
& \textbf{Empty strict premise; inherited proof issues.} Sufficiency uses Proposition~2; necessity uses Proposition~$1'$ and pairwise comparability of allocated outcomes. \\
\end{longtable}
\endgroup
\FloatBarrier

\subsection{Online supplement}
\label{sec:audit-supplement-tables}

We use DC for a difference of two continuous convex functions. For a normalized DC test, it is the difference whose absolute value cannot exceed one. Neither convex summand has a bound of its own. This matters for Lemma~S.2. When we refer to convergence in information space, we use the chain topology in the original statements. The label ``Repair available'' means that we have an independent proof of the indicated conclusion; the published argument still has a defect.

\begin{figure}[p]
\centering
\begin{tikzpicture}
\node[audit/node] (sL1) at (-5,0) {Lemma S.1\\A strictly increasing real statistic\\implies chain separability};
\node[audit/refuted] (sL2) at (0,0) {Lemma S.2\\Uniform convergence over\\normalized convex differences};
\node[audit/node] (sL3) at (5,0) {Lemma S.3\\Uniform approximation by\\differences of convex functions};
\node[audit/node] (sP1) at (-5,-2.4) {Proposition S.1\\Examples of regular\\outcome spaces};
\node[audit/qualified] (sC1) at (0,-2.4) {Corollary S.1\\Uniform convex-test convergence\\Binary counterpart proved};
\node[audit/refuted] (sAp) at (-5,-5) {S.3: approximation proof\\Step 4 confuses intrinsic\\and inherited topologies};
\node[audit/qualified] (sP2) at (2.5,-5) {Proposition S.2\\Information-preference continuity\\Binary counterpart proved};
\node[audit/qualified] (sImp) at (-5,-7.2) {General implementability theorem\\Approximation route affected};
\node[audit/qualified] (sInfo) at (2.5,-9.3) {Information application\\Proposition 2};
\draw[audit/edge] (sL1) -- (sP1);
\draw[audit/edge,dashed] (sP1) -- node[audit/note,right] {examples} (sAp);
\draw[audit/edge] (sAp) -- (sImp);
\draw[audit/edge] (sL2) -- (sC1);
\draw[audit/edge] (sL2.east) -- (2.5,0) -- (sP2.north);
\draw[audit/edge] (sC1.south east) -- (sP2.north west);
\draw[audit/edge] (sL3.south) -- (5,-3.5) -- (sP2.north east);
\draw[audit/edge] (sP1.west) -- (-7.35,-2.4) |- (sInfo.west);
\draw[audit/edge] (sP2) -- (sInfo);
\draw[audit/edge] (sImp.south) -- (-5,-8.45) -- (sInfo.north west);
\end{tikzpicture}
\caption{Supplement dependencies, with published S-numbering. The dashed
``examples'' arrow marks Proposition S.1's examples satisfying the
approximation hypotheses; they are not prerequisites for the general proof.
Lemma S.2 has an explicit counterexample with supremum \(2\).
Independent binary-state proofs below repair Corollary S.1 and
Proposition S.2 for prior $1/2$ (with a common type-Lipschitz bound for
preference continuity), leaving S.3's approximation error unresolved.
The motivational, unnumbered quasilinear calculation in S.1 is omitted.
Figure~\ref{fig:audit-application} gives the additional qualification of
Proposition 2's strict outer Spence--Mirrlees premise.}
\label{fig:audit-supplement}
\end{figure}
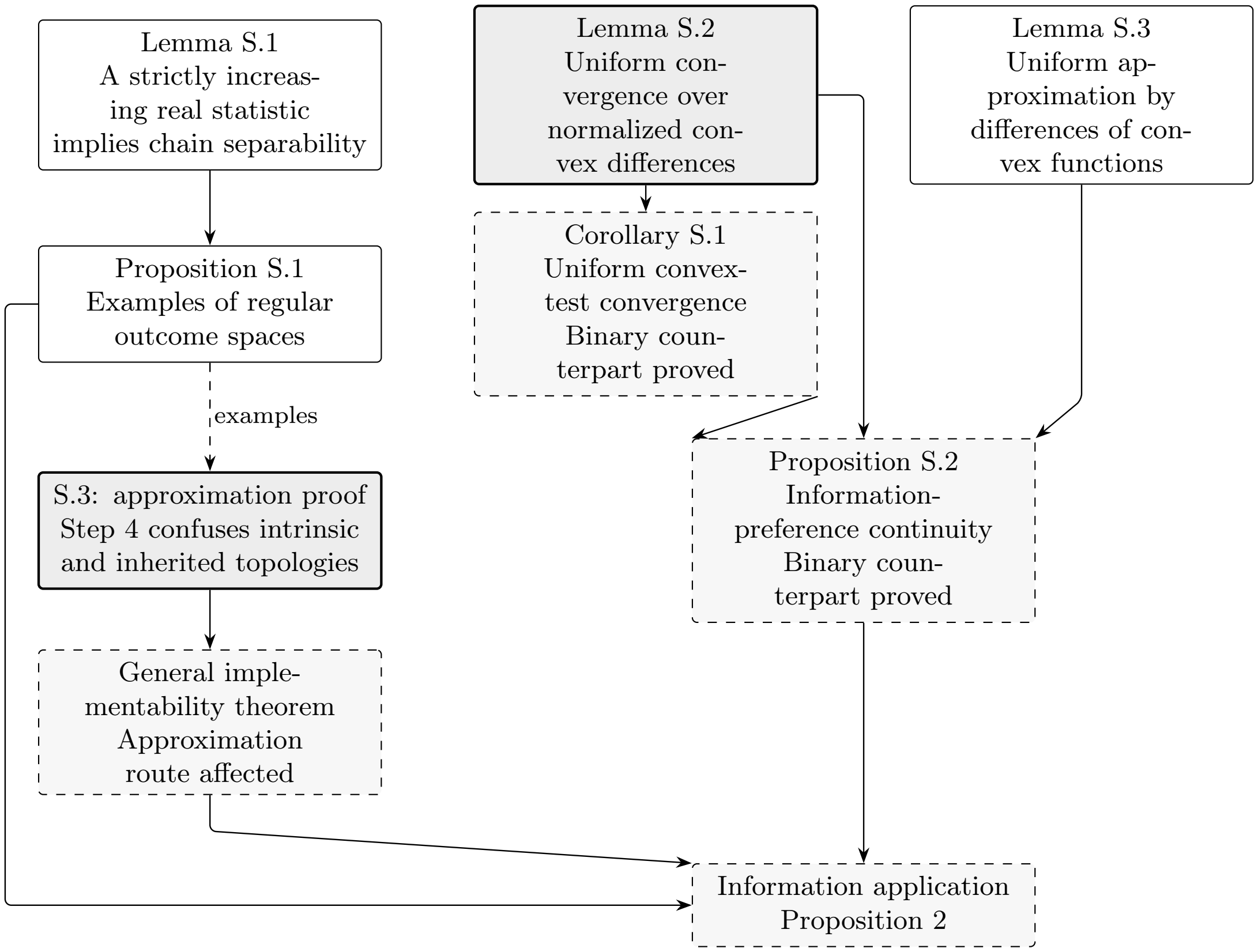
\FloatBarrier

\begingroup
\small
\setlength{\tabcolsep}{3pt}
\renewcommand{\arraystretch}{1.14}
\begin{longtable}{@{}>{\raggedright\arraybackslash}p{2.60cm}>{\raggedright\arraybackslash}p{6.30cm}>{\raggedright\arraybackslash}p{6.45cm}@{}}
\caption{Online supplement: assumptions, conclusions, and assessed scope.}
\label{tab:dependency-supplement-full}\\
\toprule
Node & Assumptions and conclusion & Assessment \\
\midrule
\endfirsthead
\multicolumn{3}{@{}l}{\textit{Table \thetable\ continued}}\\
\toprule
Node & Assumptions and conclusion & Assessment \\
\midrule
\endhead
\midrule
\multicolumn{3}{r@{}}{\textit{Continued on next page}}\\
\endfoot
\bottomrule
\endlastfoot
Unnumbered calculation\par S.1
& Quasilinearity, an increasing allocation, envelope payments, and the stated single-crossing or monotone-type-derivative conditions imply IC.
& \textbf{Supported as the standard motivating argument;} it does not supply the general approximation step. \\
Lemma S.1
& A partially ordered set admitting a strictly increasing real-valued function is chain-separable.
& \textbf{Supported under the stated hypotheses:} each chain order-embeds in the real line. \\
Proposition S.1(a--c)
& $\mathbb R^n$, $\ell^1$, and $L^1$, with their coordinate or almost-everywhere orders, satisfy $R_Y$.
& \textbf{Supported under the usual nonempty-chain convention} by midpoints, countable order bounds, and strictly increasing integral or coordinate functionals. \\
Proposition S.1(d)
& Finite-state posterior distributions with a fixed mean, ordered by Blackwell informativeness, satisfy $R_Y$.
& \textbf{Supported under the stated hypotheses} by mixtures, weak compactness, convex order, and strict Jensen inequalities. \\
Proposition S.1(e)
& The open subintervals of $(0,1)$, together with the empty set and ordered by inclusion, satisfy $R_Y$.
& \textbf{Supported under the stated conventions} by interval unions, interiors of intersections where required, and length. \\
Approximation proof\par S.3
& A regular outcome space and an increasing allocation admit continuous increasing approximations preserving endpoints.
& \textbf{Counterexample.} Step~4 identifies intrinsic chain and inherited ambient topologies; the $\mathbb R^2$ example refutes the stated approximation. \\
Lemma S.2\par S.4
& Convergence $y_n\to y$ on a chain of posterior distributions implies uniform convergence of their integrals over all normalized continuous DC tests.
& \textbf{Explicit counterexample.} For two-point mean-preserving spreads converging to $\delta_{1/2}$, a triangular test gives supremum integral discrepancy $2$ for every $n$, with all expressions defined. \\
Corollary S.1\par S.4
& Under the same convergence assumptions, integrals converge uniformly over continuous convex tests taking values in $[-1,1]$.
& \textbf{Proof gap; repair available.} The derivation uses Lemma~S.2; an independent order-sandwich argument below proves this narrower conclusion for binary states with prior $1/2$. \\
Lemma S.3\par S.4
& Every continuous function on the simplex can be uniformly approximated by continuous DC functions.
& \textbf{Supported under the stated hypotheses} by the DC algebra and Stone--Weierstrass. \\
Proposition S.2\par S.4
& The information primitives imply joint continuity of payoff on each chain times payments and types.
& \textbf{Proof gap; repair available.} The published proof uses Lemma~S.2. Fixed-test continuity and a common type-Lipschitz bound give the binary-state repair below for prior $1/2$. \\
\end{longtable}
\endgroup
\FloatBarrier

\clearpage
\section{Additional counterexamples and proof details}\label{app:audit-witnesses}
The quadratic measurability example is already proved in Theorem~\ref{thm:counter} and Proposition~\ref{prop:compactexample}. We now give the remaining witnesses from Table~\ref{tab:audit-impact}. Each comes with a complete Lean certificate that includes its hypotheses.


\subsection{A point modification in Lemma 2}
\label{app:audit-spike}

\paragraph{Claim and counterexample.}
Lemma 2 of \citet[Appendix A.4]{Sinander2022} asserts that, under the
basic assumptions, absolute continuity of the value function is
equivalent to uniform integrability of the selected imitation
quotients.  Take $\mathcal X=\{0,1\}$, $t_0=1/2$, and
\[
 f(x,t)=x,\qquad X(t)=\ind_{\{t_0\}}(t),\qquad
 V(t)=f(X(t),t)=\ind_{\{t_0\}}(t).
\]
Holding the action fixed leaves a constant type profile. Its type derivative and divided differences are therefore zero, as the basic assumptions require. Take any $h\ne0$ for which both arguments belong to $[0,1]$. Then
\[
 \chi_h(s)=\frac{f(X(s+h),s)-f(X(s),s)}h
 =\frac{\ind_{\{t_0-h\}}(s)-\ind_{\{t_0\}}(s)}h.
\]
The function is measurable and is zero except at, at most, two points. Set it to zero outside its domain as well. Then $\int |\chi_h|=0$ for every $h$, which gives uniform integrability. But $V$ has a discontinuity at $t_0$, so it cannot be absolutely continuous. This is the failed direction of Lemma~2: uniform integrability does not imply absolute continuity here. The proof calls on the AC--UI lemma of Appendix~A.1 without first obtaining the continuity of the value function that the lemma needs.

\paragraph{Scope.}
Every shifted payoff integral exists and equals zero, so the outer first-order condition holds. At $t_0$, the envelope formula fails: its sides normalized at zero are $1$ and $0$. For each $s\ne t_0$, the selected payoff is constant under sufficiently small shifts. The imitation derivative is therefore zero. The quotients converge almost everywhere, and the classical first-order condition holds. This also refutes Lemma~4(ii)(a)$\Rightarrow$(b). The example refutes the final paragraph of the original Appendix~A.7 as well. That paragraph proposes uniform integrability and almost-everywhere quotient convergence as sufficient substitutes for the classical assumptions. The main equivalence excludes this rule because it requires absolute continuity of $V$ on the side of the outer first-order condition. The Lean module \texttt{SpikeCounterexample} represents actions by \texttt{Bool}. Its \texttt{complete\_counterexample} certifies the actual quotient suprema, uniform integrability, imitation derivative, outer first-order condition, failure of absolute continuity, and failed envelope formula.

\subsection{The ambient order topology in the approximation lemma}
\label{app:audit-order-topology}

\paragraph{The two topologies.}
The approximation lemma in \citet[Appendix B.1.2]{Sinander2022} gives
its chain $C$ the relative topology inherited from the ambient partially
ordered outcome space.  Definition 6, footnote 14, defines the ambient
order topology by strict order rays.  The inherited topology need not
equal the chain's own order topology.

\paragraph{Counterexample.}
Let $\mathcal Y=\R^2$ have the coordinatewise order: $x\prec y$ means
$x_i\le y_i$ in both coordinates and $x\ne y$.
This outcome space is regular, as Proposition S.1(a) also records.
Midpoints give order density. Coordinatewise suprema and infima give
the requisite chain completeness. The strictly increasing map
$(y_1,y_2)\mapsto y_1+y_2$ gives chain separability.
For any $a=(a_1,a_2)$, four open strict order rays intersect in $\{a\}$:
\[
\begin{split}
 &\{x:(a_1-1,a_2)\prec x\}
 \cap\{x:(a_1,a_2-1)\prec x\}\\
 &\hspace{8mm}\cap\{x:x\prec(a_1+1,a_2)\}
 \cap\{x:x\prec(a_1,a_2+1)\}=\{a\}.
\end{split}
\]
The first two require $x_i\ge a_i$ and the last two $x_i\le a_i$;
$a$ belongs to all four.  Thus the ambient topology and every inherited
chain topology are discrete.

Apply the lemma to the increasing allocation $Y(t)=(t,0)$. It calls for continuous maps $Y_n:[0,1]\to C$ with $Y_n(0)=(0,0)$ and $Y_n(1)=(1,0)$. But a continuous map from a connected interval into a discrete space can have only one value. It cannot meet both endpoint conditions, even if we drop pointwise convergence. Step~4 of Supplement~S.3 identifies the chain with an interval in the chain's own order topology. For the claimed homeomorphism, however, the chain carries the inherited topology. The argument does not work there.

\paragraph{Scope and repair.}
We have thus disproved the approximation lemma and shown why Step~2 of the implementability proof fails. The example does not disprove the implementability conclusion under the other assumptions. To fix the proof with intrinsic chain order topologies, one must also prove that preferences are continuous in those topologies. Continuity in a finer inherited topology, which may even be discrete, will not suffice. The \texttt{OrderTopologyAudit} module checks regularity of $\mathbb R^2$, the generated and inherited topologies, and the obstruction for every containing chain in \texttt{complete\_\allowbreak approximation\_\allowbreak counterexample}.

\subsection{Constant mechanisms and the strict outer Spence--Mirrlees condition}
\label{app:audit-strict-sm}

\paragraph{Literal obstruction.}
The quantifiers in Definition~7 of \citet[Section 4.2]{Sinander2022} cover every increasing allocation $Y$ and payment schedule $P$. For the strict version, the outer derivative must be strictly single-crossing in the type displacement. Footnote~17 states the requirement as $q(n)\ge0\Rightarrow q(n')>0$ for $n<n'$. Choose $y_0,p_0$ in any nonempty outcome space. The constant allocation $Y(s)=y_0$ and payment $P(s)=p_0$ are increasing. With $r=1/4$, $t=3/4$ and small enough displacements, we get
\[
 \int_r^t f(Y(s+m),P(s+m),s+n)\,ds
 =\int_r^t f(y_0,p_0,s+n)\,ds,
\]
regardless of $m$. The fixed-outcome, fixed-payment type profile is continuous on a compact interval, so this integral exists. The upper $m$-derivative is zero for every $n$ in a nondegenerate neighborhood of zero. Choose two distinct displacements there: strict single-crossing fails.

\paragraph{Scope.}
Thus no instance with nonempty outcomes and continuous fixed profiles can satisfy the literal strict condition. The reason is its universal quantification over paths, together with the weak meaning of increasing. To obtain a nonvacuous strict condition, we would have to qualify or reformulate it. This objection concerns the definition. It disproves neither a conditional theorem nor the nonstrict condition or classical strict single-crossing. Requiring measurable payments does not help, since the constant paths already qualify. In \texttt{StrictOuterSM}, we prove integrability on the tested window and compute the upper derivative as a limsup. The result \texttt{ordinary\_strict\_condition\_impossible} still holds if we test only paths with integrable payoffs and ordinary finite derivatives. We record the totalized encoding separately as \texttt{literal\_strict\_condition\_impossible}. Undefined expressions on other paths play no part in the ordinary-integral result.

\subsection{An explicit counterexample to Supplement Lemma S.2}
\label{app:audit-dc-tests}

\paragraph{Statement under audit.}
Supplement Lemma S.2 of \citet{Sinander2022} (Lemma 9 in Appendix N of
the June 2022 preprint) asserts that convergence along a Blackwell
chain in the inherited ambient order topology implies convergence in
\[
 d(y,z)=\sup_{\substack{v^+,v^-\text{ continuous convex}\\
                        |v^+-v^-|\le1}}
 \left|\int (v^+-v^-)\,d(y-z)\right|.
\]
The following chain converges in that topology but has distance $2$
at every term.

\paragraph{A convergent Blackwell chain.}
Write the binary posterior simplex as $[0,1]$. Fix prior $p=1/2$ and take $\varepsilon_n=1/(4(n+1))$ for $n=0,1,\ldots$. Each radius is in $(0,1/2)$, and the radii decrease to zero. Use these to define the Bayes-plausible laws
\[
 y=\delta_p,\qquad
 y_n=\tfrac12\delta_{p-\varepsilon_n}
       +\tfrac12\delta_{p+\varepsilon_n}.
\]
By Jensen's inequality, $y$ is the least informative law among all laws with this mean. Convexity at the two symmetric support points implies that $y_n$ is decreasing in Blackwell order, and hence these laws constitute a chain.

To show ambient convergence, fix any $z$ strictly above $y$. Since $z$ is not concentrated at its mean, it has a measurable partition of probabilities $w,1-w\in(0,1)$ with distinct conditional means $a<b$ satisfying $wa+(1-w)b=p$. Apply Jensen's inequality to each part to obtain
\[
 wv(a)+(1-w)v(b)\le\int v\,dz
\]
for every continuous convex $v$. For $0\le\varepsilon\le\min\{w(b-a),(1-w)(b-a)\}$, put $d=\varepsilon/(b-a)$. The points $p-\varepsilon,p+\varepsilon$ are convex combinations of $a,b$ with respective weights $w+d,w-d$ on $a$. Taking the average of the convexity inequalities gives
\[
 \tfrac12v(p-\varepsilon)+\tfrac12v(p+\varepsilon)
 \le wv(a)+(1-w)v(b)\le\int v\,dz.
\]
It follows that $y_n\preceq z$ eventually. Since $z\not\preceq y$, there is a continuous convex $v$ for which $\int v\,dy<\int v\,dz$. Continuity gives $\int v\,dy_n\to\int v\,dy$, and therefore $z\not\preceq y_n$ eventually. Thus $y_n\prec z$ eventually. Every subbasic neighborhood of the minimum $y$ is a lower ray $\{w:w\prec z\}$ with $y\prec z$. No upper ray contains $y$. The sequence is eventually in each of these rays and each finite intersection of them. This proves convergence in the ambient order topology and in its restriction to the displayed chain.

\paragraph{A distance that remains exactly two.}
Define the continuous piecewise-linear test
\[
 w_n(x)=
 \frac{|x-(p-\varepsilon_n)|+|x-(p+\varepsilon_n)|}
      {\varepsilon_n}
 -\left(\frac{2|x-p|}{\varepsilon_n}+1\right).
\]
The two terms are continuous convex functions. Their difference satisfies $|w_n|\le1$: it equals $1$ at $p$ and $-1$ at $p\pm\varepsilon_n$. Hence
\[
 \int w_n\,dy_n=-1,\qquad \int w_n\,dy=1.
\]
Thus $d(y_n,y)\ge2$. The expectations of a function bounded in absolute value by one can differ by at most two, so $d(y_n,y)=2$ for every $n$. All integrals are finite probability integrals. The proof of Lemma S.2 infers that an order interval is in a $d$-ball because its endpoint is. Our counterexample disproves this inference: $d$ is not monotone along Blackwell intervals. The modules \texttt{InformationWitness} and \texttt{InformationCounterexample} prove these claims for actual probability measures. Their \texttt{complete\_\allowbreak information\_\allowbreak counterexample} certifies the full ambient strict-ray topology, the inherited chain topology, convex test decompositions, integrability, and exact supremum. The certificate also proves Jensen domination and convergence.

\paragraph{Binary continuity repair.}
An independent Lean proof establishes preference continuity for binary information with prior $1/2$ under the following payoff conditions. This restricted continuity result survives the failure of uniform DC-distance convergence. Let $V(\mu,t)$ be continuous and convex in $\mu$ for each $t\in[0,1]$ and uniformly $L$-Lipschitz in type. Put $H(y,t)=\int V(\mu,t)\,dy(\mu)$. Then
\[
 |H(y',t')-H(y,t)|
 \le L|t'-t|
   +\left|\int V(\mu,t)\,d(y'-y)(\mu)\right|.
\]
Fix a continuous convex test. Its expectation is continuous in the ambient strict-ray topology. To see this, mix $y$ with weight $0<\alpha<1$ of the least or most informative law. The mixtures lie strictly below or above $y$ unless $y$ is already the corresponding extremum. Their open rays then bound nearby expectations on each side. At an extremum, that side's bound holds everywhere. For continuous convex tests taking values in $[-1,1]$, we get the same difference bound, $2\alpha$, for every test in the class. This gives uniform convergence over normalized continuous convex tests in this topology. It does not give uniform convergence over normalized differences of convex functions.

Fixed-test continuity and the common type-Lipschitz bound give joint continuity of $H$ and of every continuous monetary aggregation $g(H(y,t),p)$. This also holds on every chain with the inherited topology. The modules \texttt{InformationMixtures} and \texttt{InformationContinuity} prove these binary repairs with actual mixtures of probability laws in \texttt{convexDiscrepancy\_tendsto}, \texttt{convex\_expectation\_continuous}, and \texttt{information\_utility\_jointly\_continuous}. Further arguments are needed for the general finite-state conclusions and the separate approximation step.

\clearpage
\section{Machine-checked supplement}\label{app:formal}
There are 16 mathematical modules in the Lean~4 supplement. They prove declarations representing all nine numbered results: the four in the main text and the five in Appendix~\ref{app:representation}. They also prove the four counterexamples in Appendix~\ref{app:audit-witnesses}. For the recorded build we used Lean~4.30.0 and mathlib revision \texttt{c5ea00351c28e24afc9f0f84379aa41082b1188f}. That build checked 241 public theorem declarations, counting the supporting results. Both the build and the axiom audit passed, with no proof placeholders and no added axioms. Propositional extensionality, classical choice, and quotient soundness are the foundational dependencies. The source-paper dependency maps are separate: they audit the bibliography and the logical use of results.

In \texttt{complete\_counterexample}, one witness has differentiable profiles and a uniform Lipschitz bound. The declaration certifies its optimality, envelope formula, quotient-supremum uniform integrability, and deviation nonintegrability. We obtain the non-Lebesgue-measurable set from a rational-equivalence transversal. In \texttt{repaired\_converse}, we combine the measurable-profile representation with the shifted-integral identity, reduce to the unit interval, and extend to the endpoints. This proves absolute continuity and gives measurability and integrability of the derivative.

Lean gives the formal integral a default value when the function is outside its integrable domain. Our counterexample establishes failure of almost-everywhere measurability and integrability; for the repaired identity, we prove interval integrability. For an interval profile $p$, we take the interior derivative of $v\mapsto p(c(v))$, with $c(v)=\min\{1,\max\{0,v\}\}$. Locally, $c$ is the identity, so this agrees with the usual interior derivative. We need no derivatives at the endpoints. Clamping into $[0,1]$ extends the profiles and selected types to the real line. For each interior integration interval, this extension equals the economic payoff for every shift sufficiently near zero. The claim map lists the hypotheses and declarations for each numbered result. Bibliographic interpretation and economic discussion are outside what we formalize.

\clearpage
\section*{Declaration of LLM use}
LLM is used for research assistance, reference-search, fact-check, lean4 verification, langauge polishing, and formatting.

\end{document}